# Evaluation of Rules for Parity Checking by Asynchronous Cellular Automata

Gerhard Hasslinger[1], Ulrich Schachner[1], Rolf Hoffmann[1]

[1] Technical University of Darmstadt, Germany

**Abstract** We investigate asynchronous Cellular Automata in a broad scope of rule variants for solving the parity problem. Given a one-dimensional binary vector of cells, the task is to determine whether the parity over all cells is even or odd. Therefore, the convergence of a process of local updates within a 2-, 3- or 4-bit neighborhood is studied following a uniform, parity preserving rule. We assume asynchronous random updates according to a Markov process, which is evaluated via simulation and transient analysis. We classify rule variants with regard to their convergence behavior. We widen the scope from all-one and all-zero states to arbitrary recurrent states for classifying odd versus even parity. Beyond usual restrictions to an odd number of cells, and to cyclic systems, we also apply the rules to systems with an even number of cells and to acyclic systems, which allow for parity check options with faster convergence.

**Keywords** Asynchronous cellular automata (CA), parity check, CA rules, classification, convergence process, Markov state model

## 1 Introduction

Our objective is to explore and analyze new rules for an asynchronous Cellular Automaton (CA) that can solve the parity problem, i.e., to answer the question of whether a binary sequence (configuration, state) contains an even or odd number of ones, using only local interactions between cells.

### 1.1 Parity check for synchronous CA

The parity check is considered as a benchmark for evaluating the computational capabilities of a CA. In its classical form, it is solved for arbitrary configurations in a ring of cells of odd size with synchronous updating [2][9][10][13], until a fixed point state of all-0 is reached to indicate even parity versus all-1 for odd parity.

### 1.2 Other related work

Parallel substitution algorithms [1] provide a general and powerful synchronous computational model based on substitution rules with decentralized control. They enable modifications of a set of arbitrary target cells using a basis and a context. The CA-write model [7] allows a cell to write information to its neighbors. Thus, a cell can change not only its own state/activation but also that of its neighbors. Therefore, this model is another option to address the parity problem.

The classical approach to the parity problem assumes synchronous CA updates of all cells in one step by the same rule regarding a neighborhood of radius $r$ around each cell [2][9][10]. Then it seems open whether a unique rule involving less than 8 neighbors can be found [13]. A different approach by Fatès [5] assumes stochastic asynchronous updates of one local pattern per step. Then a 4-bit rule is sufficient for the parity check, which keeps or inverts both middle bits depending on a 4-bit neighborhood. The convergence behavior of a set of related parity check rules for asynchronous CA has been recently explored in [8].

The convergence properties of an elementary asynchronous CA are classified in [4][6] for all 256 rules, which modify the center cell depending on a 3-bit neighborhood. Recent work [11] partly extends those convergence results to rule variants that modify a pair of bits depending on a 3-bit neighborhood. (A-)synchronous CA variants are compared in another recent study [3], where update rounds involve all cells in a random permutation order as a special (a)synchronous update mode.

### 1.3 Our approach and contributions

We investigate a stochastic and fully asynchronous CA approach as also studied by Fatès [5] in a broader scope of rule variants. We include other classifying states to indicate even or odd parity, as well as an even number of cells, which is excluded in [2][5][9][10]. Acyclic systems are also included, which omit rule applications on cells requiring a cyclic wrap-around. At first, we focus on 2-bit rules on a pair of cells in each update step, which already enable a parity check with favorable convergence properties especially for acyclic systems. The results are extended to 3- and 4-bit rules. The mean convergence time is evaluated via simulation and transient analysis of the underlying Markov process for pattern with or without update.

Section 2 defines notations for the asynchronous CA environment as well as the rules and their associated Markov process for the system evolution. Section 3 gives an overview of 2-bit rules. In Section 4 the convergence behavior of rules is evaluated via simulation and the convergence properties are summarized. Section 5 confirms and extends the simulation results using a transient analysis approach, whose scalability is limited in the number of cells by exponential complexity. The work is finished with a conclusion and an outlook on future work options.

## 2 Notations and Rules for Asynchronous CA

### 2.1 System model and notations

We consider a ***system of n binary cells*** $X = (x_1, \ldots, x_n)$; $\forall k: x_k \in \{0, 1\}$. The asynchronous CA performs ***local m-bit transformations*** on the cells, depending on $m$ neighboring cells $x_k, x_{k+1}, \ldots, x_{k+m-1}$, whose binary pattern is transformed.

We assume that all $m$-bit transformations follow the same ***rule*** $R$, which overwrites a current $m$-bit pattern by a ***transformation function*** $f_R: \{0, 1\}^m \rightarrow \{0, 1\}^m$. When we denote $f_R(a_1, ..., a_m) = (\tilde{a}_1, ..., \tilde{a}_m)$ then a ***transformation step in position k*** converts a ***configuration*** $(x_1, ..., x_n)$ into $(x_1, ..., x_{k-1}, \tilde{x}_k, ..., \tilde{x}_{k+m-1}, x_{k+m}, ..., x_n)$. Those block transformations can change the entire $m$-bit block. They include ***rules with radius r***, which modify only one middle cell [2][10][11][13], where $m = 2r + 1$. We distinguish ***patterns with an update*** $f_R(a_1, ..., a_m) \neq (a_1, ..., a_m)$ by rule $R$ from others, which remain unchanged. This corresponds to active and passive neighborhood patterns in [5]. Thus, we denote ***a transformation, which changes the configuration as an update***.

### 2.2 Asynchronous versus synchronous CAs

We follow and extend work on ***asynchronous CAs*** by N. Fatès [5], where each transition step applies the local rule $f_R$ in one random position of a configuration [3][6]. On the contrary, ***synchronous CAs*** for solving the parity problem perform synchronized transitions on all cells in parallel in one step, where the local rule applies to each single cell [2][10][9][13]. However, rules for a parity check by synchronous CA seem to become non-trivial, and may require a neighborhood of more than 6 cells being involved in the local rule [2][9].

### 2.3 Acyclic versus cyclic systems

Most work on CAs for a parity check in the literature is based on a ***cyclic system***, i.e., a ring of cells $(x_1, …, x_n)$, where $x_n$ is adjacent to $x_1$. Then the local rule $f_R$ can be applied in all positions $k = 1, …, n$ with a wrap-around of the neighborhood according to a modulo $n$ evaluation of the indices $(n + j \equiv j)$.

An ***acyclic system*** of cells $(x_1, …, x_n)$ has no adjacency between $x_n$ and $x_1$ and no ring property. $m$-bit rules can be applied to cyclic and acyclic systems. However, in acyclic systems an $m$-bit neighborhood is valid only in the positions $k = 1, …, n–m+1$, whereas $m$-bit neighborhoods for $k > n–m+1$ would exceed the range of cells $(x_1, …, x_n)$.

As a consequence, local CA rule applications in an acyclic system are restricted to the positions $k = 1, …, n–m+1$, as the main difference to the cyclic system. In both cases, we choose the positions for CA transformations by a uniform random distribution over the valid range of positions. The convergence properties of the same local rule can be entirely different in the cyclic versus acyclic system, see the Sections 4.1 and 4.2 for 2-bit rules and the remark on Fatès’ rule [5] at the end of Section 4.4.

### 2.4 Rules induce a Markov process

The transformation function of a rule induces a ***discrete homogeneous Markov process*** with a finite state space consisting of $2^n$ configurations of the CA. Thus, the evolution of the CA follows a random walk between the configurations or ***states***.

In an ideal case, the Markov process of a ***parity check rule is converging towards one of two absorbing states***, which indicate even ($n_1 \bmod 2 = 0$) versus odd parity ($n_1 \bmod 2 = 1$) with regard to ***the number $n_1$ of 1-bits*** in the configuration. Absorbing states remain unchanged under rule applications in all valid positions. In the sequel, we encounter two cases of a perfect convergence of an asynchronous CA rule:

- The 2-bit ML rule considered in Section 4.2 in an acyclic system converges to the pair $0^n$ and $10^{n–1}$ of absorbing and classifying states for odd as well as even $n$, and
- Fatès’ rule [5] converges as a 4-bit rule to the pair $0^n$ and $1^n$ of absorbing and classifying states in a cyclic system, if $n$ is odd.

In general, we consider a broad set of ***parity preserving rules***, such that each update transforms an $m$-bit pattern of even (odd) parity to another $m$-bit pattern of even (odd) parity. However, not all rules converge towards a pair of absorbing states.

### 2.5 Classifying States

We can distinguish ***recurrent states*** of a Markov process, which are revisited with probability 1, and ***transient states***, which are revisited with a probability $< 1$ or otherwise left forever. Absorbing states are recurrent states. The Markov process of a considered rule ends up in ***two subsets $R_E$, $R_O$ of recurrent states*** with even ($R_E$), and odd parity ($R_O$), which can include several non-absorbing states. If $R_E$ and $R_O$ are ***irreducible*** subsets, i.e., each state in $R_E$ ($R_O$) can be reached by updates from each other state in $R_E$ ($R_O$), then we can choose ***a pair of classifying states*** $c_E \in R_E$ and $c_O \in R_O$, which are reachable with probability 1 from all states with even (odd) parity. Otherwise, in a reducible subset $R_E$ or $R_O$ we require several classifying states per subset.

In particular, we can choose $c_E = 0^n \in R_E$ and $c_O = 10^{n-1} \in R_O$ as the pair of classifying states for all evaluated rules in the sequel, except for Fatès’ rule [5]. Fatès’ rule converges to the pair of states $c_E = 0^n$ and $c_O = 1^n$ for an odd number $n$ of cells. When we apply Fatès’ rule to a CA with even $n$, we encounter an example with a reducible subset $R_E = \{0^n, 1^n\}$ and an irreducible subset $R_O$, which consists of $n^2/2$ states, see Section 4.5 for details.

## 2.6 Classification Time

In the sequel, we investigate the classification time as a basic efficiency measure of the rules. Therefore, we count the number of updates from a considered start configuration until a classifying state is entered. In our evaluations, we start from a random configuration, which is uniformly chosen with probability $2^{-n}$ among all configurations in the state space $(x_1, \ldots, x_n) \in \{0,1\}^n$. We evaluate the ***mean classification time CT*** of a rule as the mean number of updates from a random, uniformly distributed initial configuration until one of the classifying states is first entered. This definition includes rules with convergent as well as non-convergent Markov update processes. If the Markov process converges to unique absorbing states, i.e., $R_E = \{c_E\}$ for even and $R_O = \{c_O\}$ for odd parity then *CT* also represents the ***mean convergence time***.

Finally, note that *CT* only accounts for updates, which change the configuration. In addition, the transformations function $f_R$ of a rule $R$ also can leave some pattern unchanged $f_R(a_1, \ldots, a_m) = (a_1, \ldots, a_m)$. Section 4.6 evaluates the number of transformations including steps without change of the configuration. Section 5 defines transition probabilities $p_{jk}$ of the Markov process for all transformations $f_R$ and derives transition probabilities $q_{jk}$ of the embedded Markov process with focus only on updates.

# 3 2-bit Parity Check Rules for Asynchronous CAs

We first focus on rules for a pair $(x_k, x_{k+1})$ of cells in a position $k = 1, \ldots, n$, which preserve the parity by inverting the bit patterns on each cell pair:

$(x_k, x_{k+1}) \rightarrow (1 - x_k, 1 - x_{k+1})$ or, as transformations P, M, L, R of the bit pair pattern:

P (Plus two 1-bits): $00 \rightarrow 11$, M (Minus two 1-bits): $11 \rightarrow 00$,

L (shift “1” to the left): $01 \rightarrow 10$, and R (shift “1” to the right): $10 \rightarrow 01$.

In general, there are 16 rules, which partially invert the 2-bit pattern 00, 01, 10, and 11. We denote a rule as a subset of the 4 pattern updates {P, M, L, R}, e.g. the ML rule executes the transformations M and L, but omits P and R, such that the pattern 00 and 10 remain unchanged.

On a closer look, it is sufficient to focus on 4 out of those 16 rules, because the others have equivalent behavior due to configuration symmetries of the CA [6][11].

We exclude rules, if there are configurations, from which updates cannot enter one of both classifying states $0^n$ and $10^{n-1}$.

Consequently, we exclude the rules LR, L, R and {} because they leave the number $n_1$ of 1-bits in the configuration unchanged. The rules PM, P and M are excluded because they have no updates to change configurations of the type $0101 \ldots 01$. Finally, four relevant 2-bit rules remain for asynchronous CAs, see Table 1:

Table 1: The four relevant 2-bit rules

| Rule | Pattern Updates | Comment |
|---|---|---|
| **PMLR** | $11 \leftrightarrow 00, 01 \leftrightarrow 10$ | $0 \leftrightarrow 1$-balanced rule with bidirectional shifts |
| **PML** | $11 \leftrightarrow 00, 01 \rightarrow 10$ | $0 \leftrightarrow 1$-balanced rule with shifts of 1-bits to the left |
| **MLR** | $11 \rightarrow 00, 01 \leftrightarrow 10$ | Rule for reducing 1s and bidirectional shifts |
| **ML** | $11 \rightarrow 00, 01 \rightarrow 10$ | Rule for reducing 1s and shifts of 1-bits to the left |

All other rules that have not been excluded are equivalent to one of those 4 rules, i.e.,

PMR $\equiv$ PML, PR $\equiv$ PL and MR $\equiv$ ML via left $\leftrightarrow$ right rotation of the configuration and

PLR $\equiv$ MLR, PL $\equiv$ ML and PR $\equiv$ MR via bitwise exchange of 0- and 1-bits.

Both symmetries are also exploited in classifications and analysis of 3-bit rules [6][11].

# 4 Computational Evaluation of the Mean Classification Time

## 4.1 Classification by 2-bit rules in a cyclic system

We use simulation and analytical arguments in order to study the mean classification time $CT$ of the four 2-bit rules PMLR, PML, MLR and ML from a randomly chosen start configuration towards the classifying states $0^n$ and $10^{n-1}$.

The convergence behavior of both $0 \leftrightarrow 1$-balanced rules differs from rules for reducing 1s. Both rules PMLR and PML induce an ergodic Markov process on all $2^{n-1}$ states with the same even or odd parity. This process visits each of the $2^{n-1}$ configurations with the same steady state probability $1/2^{n-1}$ and does not converge.

We choose the states $0^n$ and $10^{n-1}$ of the Markov chain as classifying states to indicate even versus odd parity, both as recurrent states. We measure the mean classification time $CT$ by the number of updates until reaching $0^n$ or $10^{n-1}$ for the first time from a random, uniformly distributed initial configuration. The $CT$ of both rules PMLR and PML is exponentially increasing with the ring size $n$, because about half of the subspace of $2^{n-1}$ states is visited beforehand, see Table 2.

Table 2: Mean classification time $CT$ until a first entrance into $0^n$ or $10^{n-1}$ from a random start configuration for the balanced 2-bit rule PMLR

| Ring Size $n$ | 5 | 7 | 9 | 11 | 13 | 15 | 17 | 19 | 21 | 23 |
|---|---|---|---|---|---|---|---|---|---|---|
| Mean $CT$ | 16.8 | 73.4 | 293.4 | 1221 | 4448 | $1.8 \cdot 10^4$ | $6.8 \cdot 10^4$ | $2.8 \cdot 10^5$ | $1.1 \cdot 10^6$ | $4.4 \cdot 10^6$ |

On the other hand, the rules MLR and ML imply a Markov process with more favorable but still imperfect convergence properties. We observe that the number $n_1$ of cells of value $x_k = 1$ (1-bits) in a configuration is reducing down to $\leq 1$ during the update process for both rules. Each step of the MLR and ML rule either preserves $n_1$ for L-/R-shifts ($01 \leftrightarrow 10$), or reduces $n_1$ when M: $11 \rightarrow 00$ is applied. Finally, the state $0^n$ is the only recurrent and thus absorbing state for even parity ($R_{\mathrm{E}} = \{0^n\}$), while all states with $n_1 = 1$ form the class of recurrent states $R_{\mathrm{O}} = \{0^k 1 0^{n-k-1} \mid k = 0, \ldots, n-1\}$ with odd parity. Once the update process has entered $R_{\mathrm{O}}$, it stays within $R_{\mathrm{O}}$.

## 4.2 Classification by 2-bit rules in an acyclic system

Next, we consider the same 2-bit rules PMLR, PML, MLR and ML in an acyclic system. As the only difference to Section 4.1, the rule is not applied to the pair $(x_n, x_1)$. This has no essential impact on the PMLR and PML rules, which still follow a recurrent Markov chain without convergence tendency.

However, the ML rule improves to the desired fast convergence in acyclic systems. The ML rule either shifts 1-bits of a configuration towards the first positions via left-shift L, or eliminates two 1-bits via transition M. This also implies an acyclic Markov process of transitions, such that no configuration is revisited. 1-bits disappear in the configuration from right to left and the acyclic Markov process converges to $0^n$ for even parity or to $10^{n-1}$ for odd parity as absorbing states.

Moreover, the 2-bit ML rule has a ***maximum classification time*** $CT_{\max} = n(n-1)/2$. For a proof, we observe that a 1-bit in position $k$ ($x_k = 1$) of a configuration can undergo a maximum number of $k-1$ left-shifts of type L: $01 \rightarrow 10$, until it is in the first position. On the whole, this implies a maximum $\sum_{k=2}^{n} (k-1) = n(n-1)/2$ of type L updates.

In addition, there are updates of type M: $11 \rightarrow 00$, which remove two 1-bits. This also reduces options of type L updates, such that each type M update is further reducing the classification time. The maximum of $n(n-1)/2$ updates is encountered from a start configuration $1^n$, if type M updates are performed only in the first position.

As a final note, a synchronized update process, which applies the 2-bit rule ML in decreasing order of the positions $k = n-1, n-2, \ldots, 2, 1$, would perform the parity check in $n-1$ update steps and delivers the parity result in the first cell.

## 4.3 Simulative evaluation of 2-bit rules

We have simulated the mean classification time $CT$ until the MLR and ML rule enter the state $0^n$ for even parity or the state $10^{n-1}$ for odd parity. We start the simulations from a random, uniformly chosen configuration with probability $2^{-n}$ in each state. Then we perform transition steps according to a rule at randomly chosen positions. We count the number of update steps until a classifying state is entered. Transitions without an update are considered later in the evaluations of Section 4.6.

The results in Figure 1 are obtained as the mean values over 10 000 simulation runs to reduce a high standard deviation encountered in each single run. The ML rule is shown to outperform the MLR rule in a cyclic system and achieves by far the fastest convergence in the acyclic system.

On the other hand, the MLR rule has a larger mean classification time in the acyclic system. Most of the classification time is spent in states with a few 1-bits in the configuration. A 1-bit in a position $> n/2$ needs more time in the acyclic system to be shifted towards first position for entering the classifying state $10^{n-1}$, which can be entered faster in the cyclic system via wrap-around directly from position $n$.

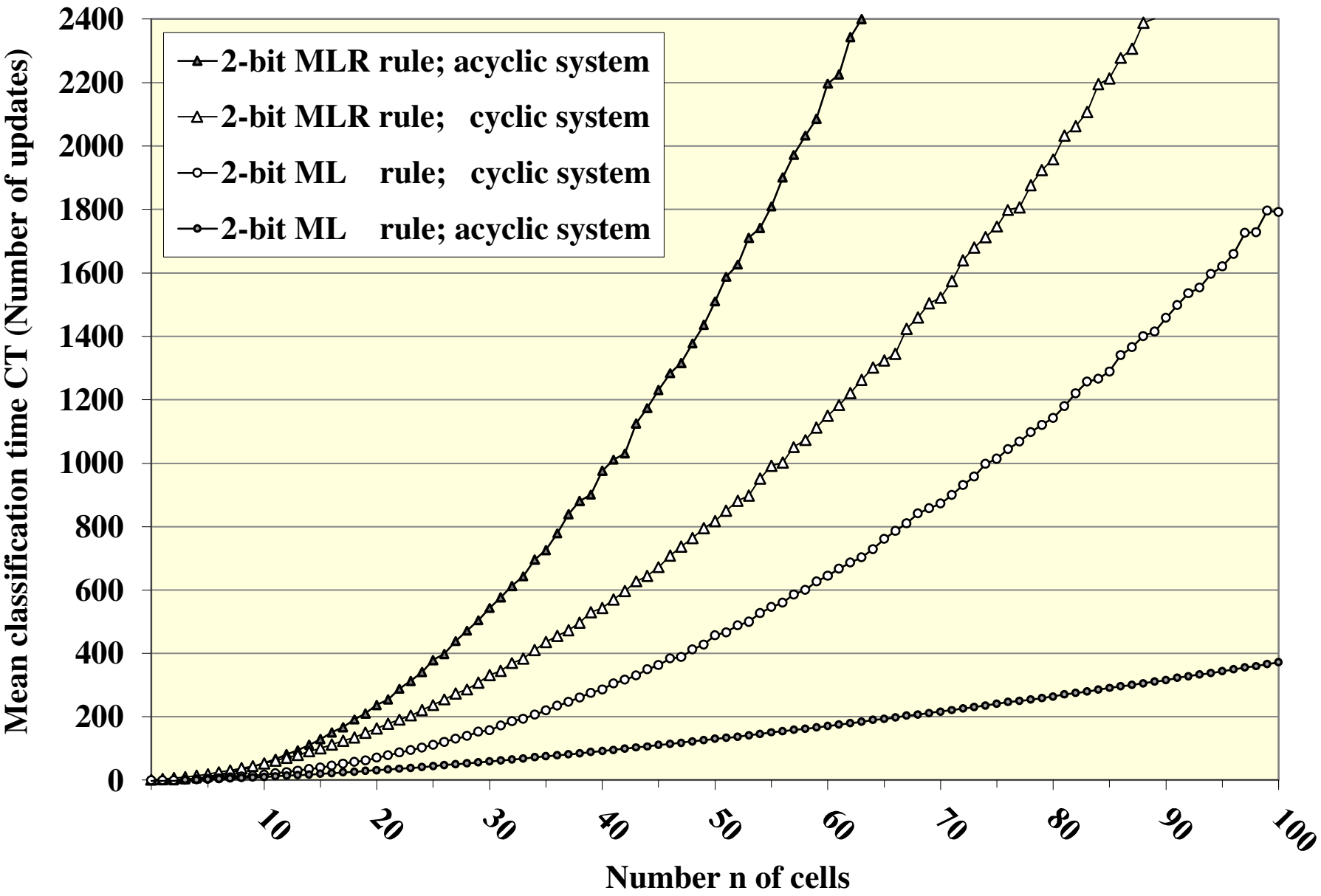

Figure 1: Mean classification time of 2-bit rules

### 4.4 Evaluation of 3-bit and 4-bit rules

We extend the classification and convergence time evaluation to 3- and 4-bit rules. We consider a few promising examples out of a huge number of such rules by extending the ML rule variant. Therefore, all 3-bit (4-bit) patterns with even parity are assigned to 000 (0000) and all patterns with odd parity to 100 (1000), respectively. Thus, 1-bits are eliminated and/or shifted to the left as far as possible. In particular, we consider the following rules:

3-bit rule R3: $\{110, 101, 011, 000\} \rightarrow 000;\quad \{111, 100, 010, 001\} \rightarrow 100;$

4-bit rule R4: $\{1111, 1100, 1010, 1001, 0110, 0101, 0011, 0000\} \rightarrow 0000;$
$\{1110, 1101, 1011, 0111, 1000, 0100, 0010, 0001\} \rightarrow 1000.$

Both rules again converge to the absorbing states $0^n$ for even and $10^{n-1}$ for odd parity in an acyclic system for $n \geq 3$ (R3 rule) or $n \geq 4$ (R4 rule). In a cyclic system, the same recurrent subsets $R_{\mathrm{E}} = \{0^n\}$ for even parity and $R_{\mathrm{O}} = \{0^k 1 0^{n-k-1} \mid k = 0, \ldots, n-1\}$ for odd parity are obtained for the 2-bit ML rule as well as the R3 and R4.

Figure 2 shows simulation results of the mean classification time $CT$ for the rules R3 and R4 with classifying states $0^n$ and $10^{n-1}$, as compared to the mean convergence time to both states in the acyclic system.

Both rules R3 and R4 reduce the mean classification time of the 2-bit ML rule down to less than half as compared to Figure 1. The improvement is obtained on account of a larger 3-/4-bit neighborhood with more cells being updated per step.

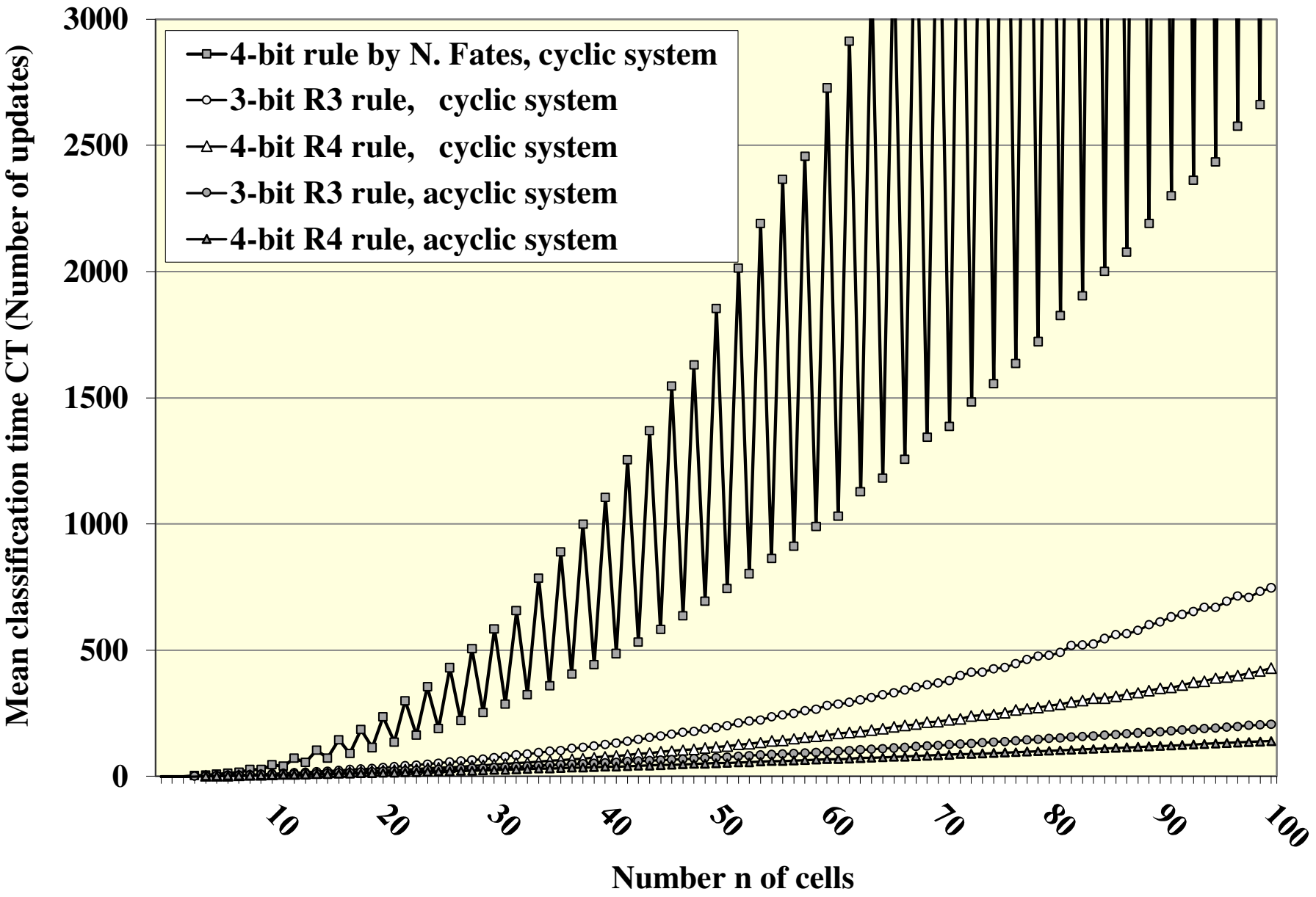

Figure 2: Mean classification time of 3-bit and 4-bit rules

## 4.5 Evaluation of Fatès’ rule

A study by N. Fatès [5] evaluates a cyclic 4-bit balanced rule for the parity check of an asynchronous cellular automaton, which inverts the middle pair of cells:

Fatès’ rule: $(x_k, x_{k+1}) \rightarrow (1 - x_k, 1 - x_{k+1})$, if and only if $x_{k-1} \neq x_k$ or $x_{k+1} \neq x_{k+2}$.

This CA rule is applied in random, uniformly chosen positions $k = 1, \ldots, n$ of the current configuration with a corresponding Markov convergence process. Favorable convergence properties are proven for the 4-bit balanced rule towards the classifying states $0^n$ or $1^n$ in a cyclic system with odd ring size $n$ [5]. The rule implies that the number of bit changes in the configuration, i.e., the number of positions $k$ with $x_k \neq x_{k+1}$ is not increasing per update step. This is similar to the decreasing trend in the number of 1-bits of the previous 2-/3-/4-bit ML rules.

Figure 2 includes results of our simulations of the mean classification time $CT$ for Fatès’ balance rule[5]. For odd ring sizes, Fatès’ 4-bit rule is converging to $0^n$ or $1^n$, where the mean classification time is longer than for the 2-/3-/4-bit ML rules.

For even ring sizes $n$, Fatès’ rule has two recurrent states $R_{\mathrm{E}} = \{0^n, 1^n\}$ with even parity, which are both absorbing. For even ring sizes $n$ and odd parity, the rule approaches a class of $n^2/2$ recurrent states with two bit changes over the cyclic cell range, i.e., $R_{\mathrm{O}}$ consists of the set of states $\{1^{2m-1}\, 0^{n-2m+1} \mid m = 1, \ldots, n/2\}$ and all cyclic shifts of each state in this set. Figure 2 indicates about 3-fold longer $CT$ of Fatès’ rule for even $n$ than for an odd ring size $n-1$, based on the classifying states $0^n$, $1^n$ and $10^{n-1}$.

As a final remark, Fatès’ rule can also be applied in an acyclic CA system with $n \geq 4$ cells. However, then the cells in the positions 1 and $n$ remain unchanged, such that further update pattern would have to be added for a parity check on the entire range.

## 4.6 Transitions with and without updates

The mean classification time $CT$ is taking only updates into account. However, except for the 2-bit PMLR rule, the random choice of positions often stumbles upon patterns, which are checked but remain unchanged. There are $n$ start positions for $m$-bit pattern an in a cyclic system. Then the probability that the next transition leads to a state change is $k/n$, when $k$ of those $n$ patterns lead to an update by a given rule. An acyclic system has update probability $k/(n-m)$ for $k$ out of $n-m$ randomly chosen positions. The number of transitions until the next state change is geometrically distributed.

We evaluate the ***mean number of steps without state change*** before the next update for the whole classification process, starting from a random initial state. The results in Figure 3 show an almost linear increase of steps without change with the number $n$ of cells in a range $0.1n - 0.4n$ for the considered rules.

The evaluations show that many transitions are performed in configurations close to an absorbing state, where the $m$-bit pattern $0^m$ is prevalent in most of the positions, which remains unchanged, while there are only a few positions ($k \leq 3$) with non-zero pattern which can trigger a state change. We can assume that steps without an update consume less energy, which only check the pattern without modification.

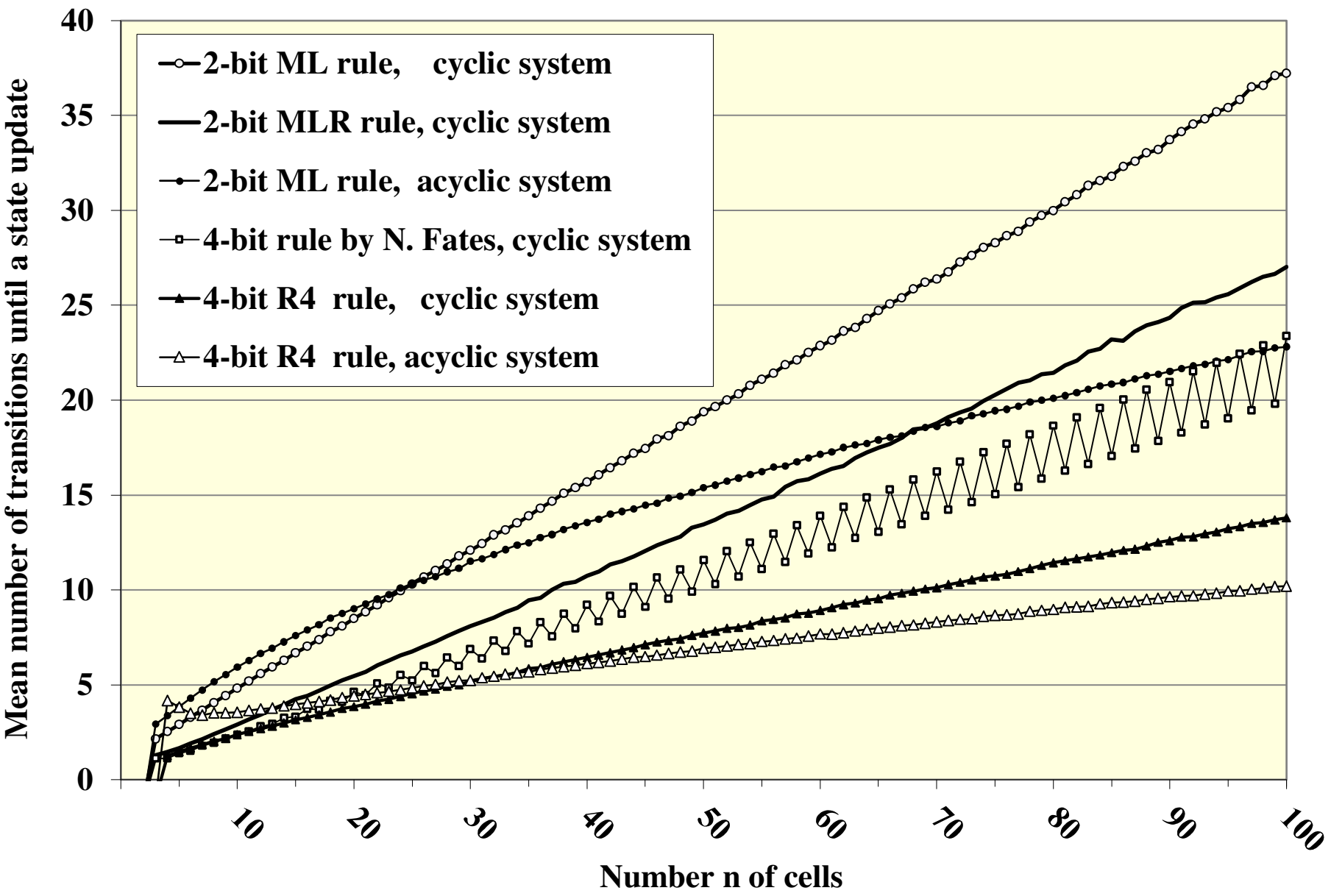

Figure 3: Mean number of transition steps until the state changes during classification

## 4.7 Summary of the convergence and classification properties of the rules

We summarize the convergence properties of the evaluated rules for asynchronous CA. The sets $R_E$, $R_O$ of recurrent states of the Markov process are provided in Table 3 for each rule together with an estimate of the mean classification time $CT$. The Markov process is converging for even (odd) parity, if $R_E$ ($R_O$) consists of a single state.

Table 3: Recurrent states and mean classification time of CA rules

| Update Rules | Set of Recurrent States including Absorbing States | | Mean Classification Time $CT$<br>*) Classifying States $0^n$ and $10^{n-1}$ | |
|---|---|---|---|---|
| in a Cyclic System | $R_E$: Even Parity | $R_O$: Odd Parity | | |
| 2-bit PMLR rule | $2^{n-1}$ States | $2^{n-1}$ States | *) $\approx 0.525 \cdot 2^n$ | |
| 4-bit rule by Fatès for odd $n$ [5] | $0^n$ | $1^n$ | $\approx 0.333 \cdot n^{1.96}$ with Classifying States $0^n$ and $1^n$ | |
| for even $n$ | $0^n$ and $1^n$ | $n^2/2$ states with 2 bit changes | $\approx 0.900 \cdot n^{2.04}$ with Classifying States $0^n$, $1^n$ and $10^{n-1}$ | |
| 2-bit MLR rule | $0^n$ | $10^{n-1}$, | *) $\approx 0.300 \cdot n^{1.99}$ | |
| 2-bit ML rule | | $010^{n-2}$, | *) $\approx 0.163 \cdot n^{2.02}$ | |
| 3-bit R3 rule | | …, | *) $\approx 0.106 \cdot n^{1.93}$ | |
| 4-bit R4 rule | | $0^{n-1}1$ | *) $\approx 0.053 \cdot n^{1.95}$ | |
| in an Acyclic System | | | $CT$ | $CT_{max}$ |
| 2-bit ML rule | $0^n$ | $10^{n-1}$ | *) $\approx 0.375 \cdot n^{1.5}$ | $n(n-1)/2$ |
| 3-bit R3 rule | | | *) $\approx 0.216 \cdot n^{1.49}$ | $< n(n-1)/2$ |
| 4-bit R4 rule | | | *) $\approx 0.158 \cdot n^{1.47}$ | $< n(n-1)/2$ |

The rules in the acyclic system and the 4-bit rule proposed by N. Fatès [5] for odd ring size $n$ show strict convergence towards two absorbing states to distinguish even and odd parity. For the other rules in a cyclic system, the Markov process is ending up in the state $0^n$ for even parity or in a set of states with a single 1-bit for odd parity. Then we again choose one of those states, i.e., $10^{n-1}$ as the classifying state.

Moreover, Table 3 compares the mean classification time $CT$ of the considered rules based on the number of configuration updates. We approximate $CT$ by a function of the type $CT(n) \approx \alpha \cdot n^{\beta}$ depending on the number $n$ of cells. The parameters $\alpha$ and $\beta$ are determined for an exact match of the simulation results $CT(n_{max})$ and $CT(n_{min})$ on the two boundary values $[n_{min}, n_{max}]$ of a range for $n$ as follows:

$$CT(n) \approx \alpha \cdot n^{\beta}, \quad \beta = \log(CT(n_{max}) / CT(n_{min})) / \log(n_{max} / n_{min}), \quad \alpha = CT(n_{min}) / n^{\beta}_{min}.$$

Beyond the results in Figure 1 and Figure 2 for $n \leq 100$, we performed simulations up to $n_{max} = 1000$ and we refer to $n_{min} = 100$ to obtain $\alpha$ and $\beta$ for the rules in Table 3. The obtained approximations of the mean classification times are close to a quadratic complexity $O(n^2)$ in cyclic systems, and close to $O(n^{1.5})$ in acyclic systems.

The results for cyclic systems are subject to considerable standard deviations $\sigma$ up to $\sigma/\mu = 10\%$ of the mean value $\mu$ for a ring size $n_{max} = 1000$. In acyclic systems, the convergence times are essentially shorter, thus enabling for simulation results with $\sigma/\mu < 1\%$. The approximation $CT(n) \approx \alpha \cdot n^{\beta}$ deviates from the simulation results by $< 2\%$ over the range $100 \le n \le 1000$. However, we have no evidence whether this behavior continues for $n > 1000$. In the acyclic system, the three evaluated rules are proven to converge within $CT_{\max}(n) \le n(n-1)/2$ updates.

# 5 Transient Analysis of the Classification Time

Next, we apply a transient analysis to the Markov processes. Let $X^{(t)}$, $t = 1, 2, \ldots$ denote the Markov chain of configurations after $t$ steps with ***transition probabilities*** $p_{ij} = P(X^{(t+1)} = j \mid X^{(t)} = i)$, where configurations $X^{(t)} = (x_1^{(t)}, \ldots, x_n^{(t)})$ are represented as numbers $X^{(t)} \in \{0, 1, \ldots, 2^n - 1\}$ derived from binary values $X^{(t)} = \Sigma_j 2^{j-1} x_j^{(t)}$.

The state transitions of the Markov chain are predefined by the rule. We denote the successor state of a transition step in position $m$ of a configuration $X^{(t)} = i$ by the rule $R$ as $S_R(i, m)$. The position $m$ of each transition step is randomly and uniformly chosen over the valid range. Then we obtain the transition probabilities

$$p_{ij} = \sum_{m=1}^{n} \frac{\delta_{jS_R(i,m)}}{n} \quad \text{for a cyclic system, and}$$

$$p_{ij} = \sum_{m=1}^{n-m+1} \frac{\delta_{jS_R(i,m)}}{n-m+1} \quad \text{for an acyclic system,}$$

where $\delta_{jk}$ is Kronecker’s Delta: $\delta_{jk} = 1$ if $j = k$ and $\delta_{jk} = 0$ if $j \ne k$.

$X^{(t)}$ includes transitions without update, such that $X^{(t+1)} = X^{(t)}$, whereas the previous evaluations of the mean classification time $CT$ are restricted to steps with an update. Therefore, we consider the embedded Markov chain $Y^{(t)}$, which excludes transitions without update in all states except for absorbing states. The transition probabilities $q_{ij}$ of $Y^{(t)}$ are derived from $p_{ij}$, such that $q_{ii} = 0$ if $p_{ii} < 1$ and otherwise $q_{ii} = p_{ii} = 1$:

$$q_{ij} = P(Y^{(t+1)} = j | Y^{(t)} = i) = \begin{cases} p_{ij}/(1 - p_{ii}) & \text{if } j \ne i \text{ and } p_{ii} < 1; \\ 0 & \text{if } j = i \text{ and } p_{ii} < 1; \\ p_{ij} & \text{if } p_{ii} = 1. \end{cases}$$

Finally, we can iteratively calculate the state probabilities $P(X^{(t+1)} = j)$ after $t+1$ transition steps and $P(Y^{(t+1)} = j)$ after $t+1$ updates:

$$P(X^{(t+1)} = j) = \sum_{i=0}^{2^n-1} P(X^{(t)} = i)\, p_{ij}; \quad P(Y^{(t+1)} = j) = \sum_{i=0}^{2^n-1} P(Y^{(t)} = i)\, q_{ij}.$$

The transient analysis starts from a uniform distribution $\forall j: P(X^{(0)} = j) = P(Y^{(0)} = j) = 2^{-n}$ on all $2^n$ configurations, which was also the starting point of the simulative evaluations.

## 5.1 Transient analysis of the 2-bit ML rule in an acyclic system

Figure 4 shows results of the transient analysis for the 2-bit ML rule for an acyclic system for $n = 10$ cells. The probabilities of both absorbing states $0^n$ and $1\,0^{n-1}$ for even and odd parity are shown, as well as for 9 classes of states, whose binary representation ends with 1 or with $1\,0^m$ for $m = 1, \ldots, 8$ zeros. The class of states ending with $1\,0^m$ comprises $2^{n-m-1}$ states. The Markov process starts in a state of this class with probability $2^{-m-1}$. Figure 4 shows how those state probabilities are shifting from those classes towards 49.8% probability in each of both absorbing states after 25 updates. The 2-bit ML rule has a maximum convergence time of $n(n–1)/2 = 45$, but the maximum of 45 is seldomly encountered. The mean convergence time for $n = 10$ is 10.572 updates.

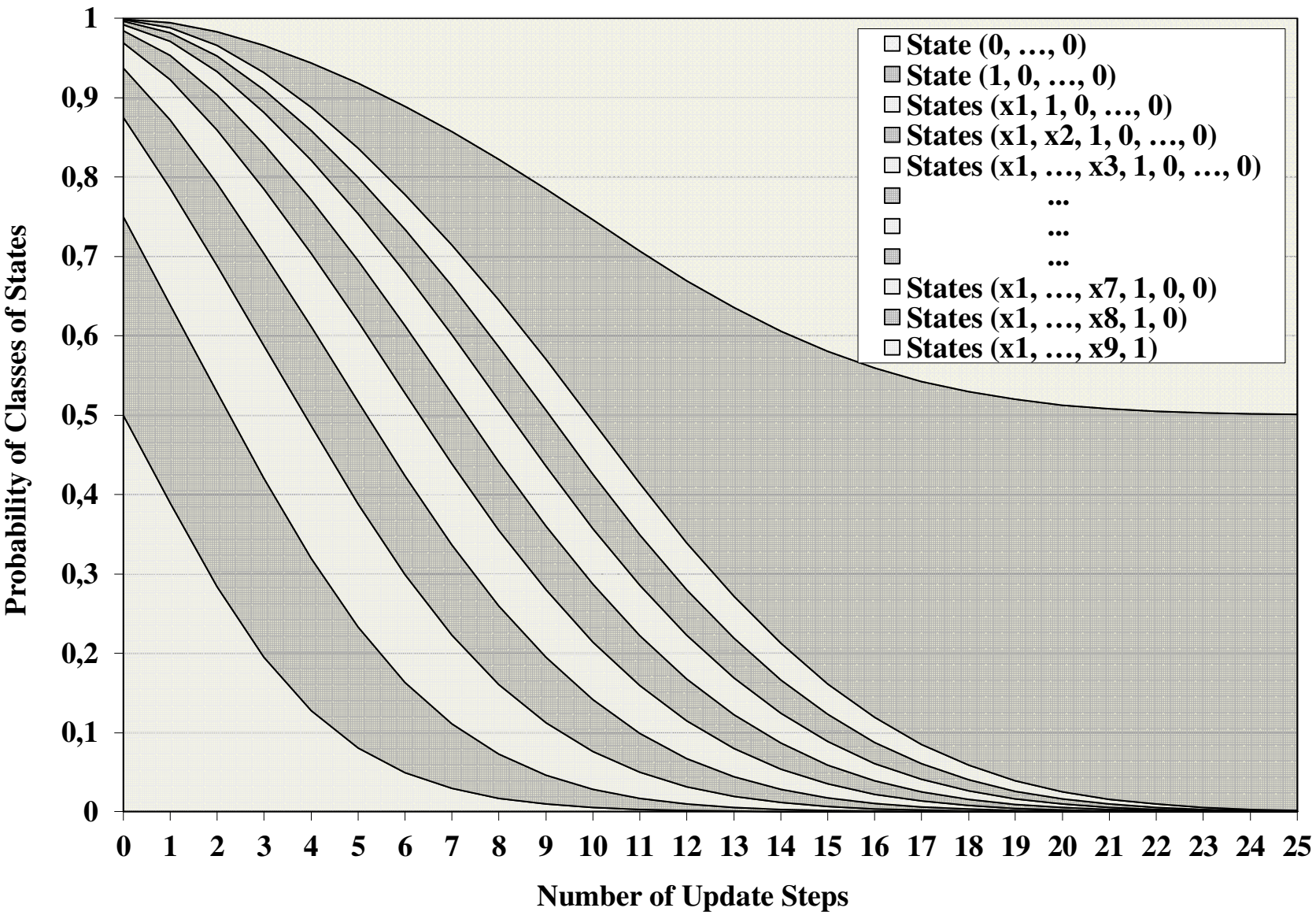

Figure 4: Transient analysis of probability shifts towards both absorbing states

In general, the transient analysis provides numerical exact results of the state probabilities and derived measures, such as the distribution, mean value, variance and quantiles of the convergence time, whereas simulation results are subject to a standard deviation. We focus on the mean values and leave other measures for future study.

However, the transient analysis requires storage for the probabilities of $2^n$ states and a computational complexity of $n \cdot 2^n$ per update step. Thus, the analysis becomes increasingly complex for large $n$, whereas simulations are scalable for arbitrary $n$.

## 5.2 Transient analysis of the 4-bit rule proposed by N. Fatès

In a second case study, we apply the transient analysis to Fates’ balanced rule [5] with absorbing states $0^n$ for even parity and $1^n$ for odd parity, see Section 4.4. Figure 5 illustrates shifts of the probability distribution towards both absorbing states within the first 100 update steps for a ring of size $n = 21$ in a cyclic system.

Starting again from a uniform distribution, Fatès’ rule leads to a decreasing number of bit changes in the configurations during the convergence process. Initially, over 40% of all possible configurations include more than 10 bit changes. Figure 5 reveals a fast reduction of the probability of states with >10 bit changes from 40% down to 1% already after 10 updates. Moreover, the probabilities of state classes with 2, 4, …, 10 bit changes are shown. It is apparent that states with 2 bit changes are dominant after 50 - 100 update steps with a slow convergence towards both absorbing states.

Configurations with many bit changes lead to a high percentage of updates to states with a reduced number of bit changes. About 42% of the transitions from states with >10 bit changes lead to a configuration with less bit changes.

However, in the class of states with two bit changes only $2n$ out of $n(n-1)$ configurations have a transit to an absorbing state via a single out of three pattern leading to an update. Therefore, the convergence from this prefinal class to the absorbing states is slow, as confirmed by the transient analysis results in Figure 5. A detailed analysis by N. Fatès [5] represents this prefinal phase, which is spent in configurations with two bit changes, as a one-dimensional Markov chain. The mean classification time derived from the Markov analysis shows a quadratic increase $O(n^2)$ for update steps and even a cubic increase $O(n^3)$ for all transitions including steps without update.

The mean classification time in the example of Figure 5 is $CT \approx 136.6$ updates and over 500 updates are required until reaching an absorbing state with 99% probability.

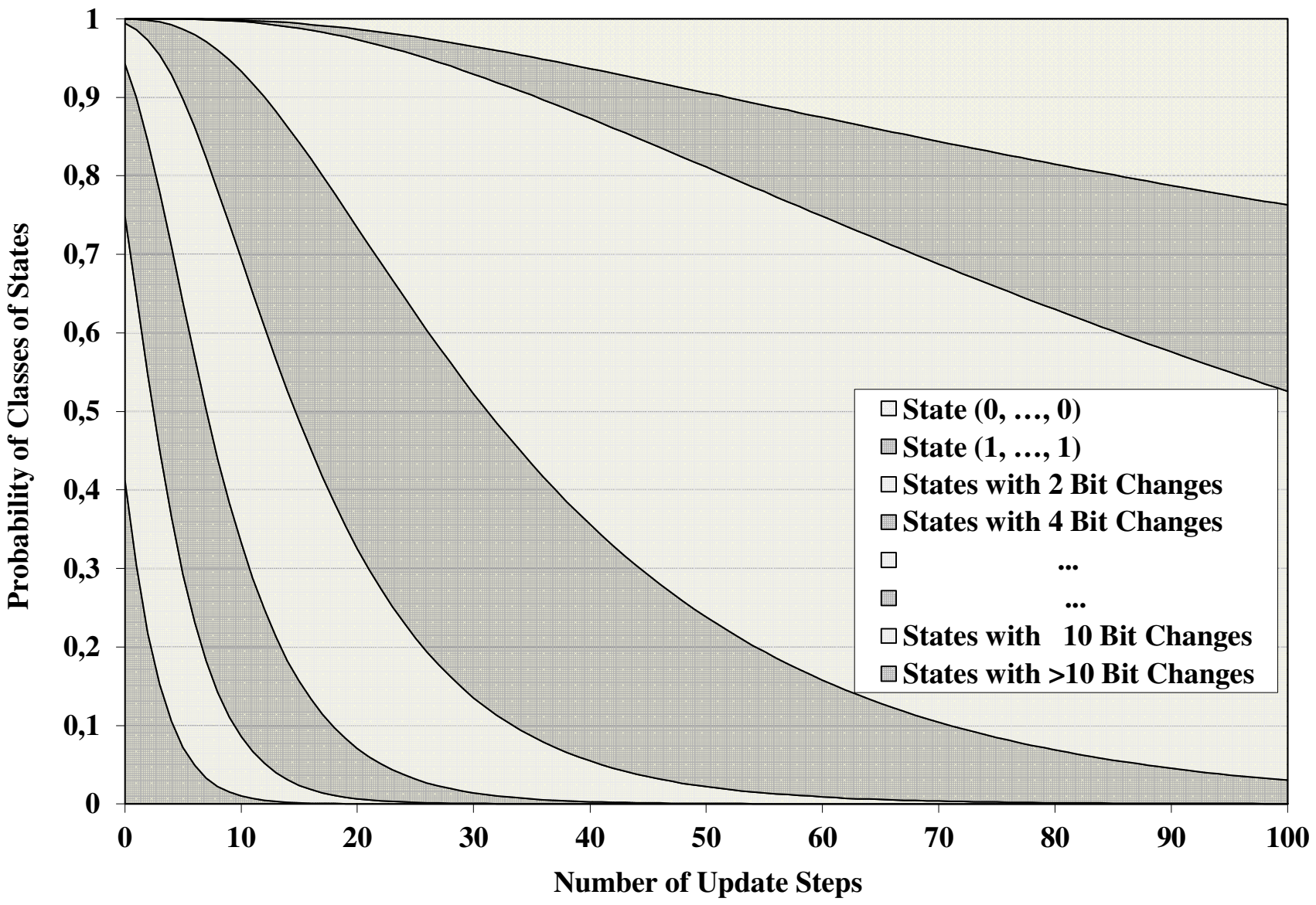

Figure 5: Transient analysis for update steps by Fatès’ rule [5] for the ring size 21

## 6 Conclusions and Future Work

We investigated the classification time and properties of parity check rules on local 2-, 3- and 4-bit neighborhood patterns of an asynchronous CA in a broad context including specific classifying states as well as cyclic and acyclic systems. The mean classification time of rules is evaluated with most promising performance of fast converging parity check rules for acyclic systems with a maximum convergence time of $n(n-1)/2$ update steps. However, asynchronous CA systems still involve a considerable number of rule checks without a state change. A transient analysis gives valuable insights into the shifts of the probability of state classes, which are traversed during the update process, but this approach is not scalable for a large number $n$ of cells.

As topics for future work, the Markov chains of the update process can be analyzed in more detail and additional performance measures, e.g., the variance of the classification time can be included. Variants of synchronous and asynchronous CA update processes can be compared. More complex computation tasks beyond a parity check can also be studied. A closer look at the energy consumption for transitions with and without update is desirable [14].